\documentclass[article, shortnames, nojss]{jss}

\usepackage{orcidlink, thumbpdf, lmodern}

\usepackage{amsmath, amssymb, caption, subcaption, multirow}
\usepackage{graphicx}
\usepackage{tikz}
\usetikzlibrary{shapes.geometric}

\usepackage[symbol]{footmisc}
\usepackage{perpage}
\usepackage{bm}
\usepackage{booktabs}
\MakePerPage{footnote}

\newcommand{\vect}[1]{\mathbf{#1}}
\renewcommand{\epsilon}{\varepsilon}

\author{Andrew Iskauskas~\orcidlink{0000-0003-2825-3651} \\ Durham University \And Adam J. Stone~\orcidlink{0009-0004-0058-6117} \\ James Cook University \\ Queensland \And Leo Thomson \\ Feasibly \AND Lewis Maltby \\ Durham University \And John Paul Gosling \orcidlink{0000-0002-4072-3022} \\ Durham University}
\Plainauthor{Andrew Iskauskas,  Adam J. Stone, Leo Thomson, Lewis Maltby, John Paul Gosling}

\title{\pkg{AddiVortes}: (Bayesian) Additive Voronoi Tessellations Package}
\Plaintitle{AddiVortes: (Bayesian) Additive Voronoi Tessellations Package}
\Shorttitle{The AddiVortes Package}

\Abstract{
We describe a new \proglang{R} package, \pkg{AddiVortes}, which implements Bayesian additive tessellations. While conceptually similar to Bayesian additive regression trees (BART), it maintains significant advantages due to the flexible structure of the tessellation and straightforward extensibility to exotic covariate types and spaces without requiring modifications to the MCMC algorithm used for backfitting. The package demonstrates generally better predictive performance compared to other approaches (including BART), and with most functionality implemented in C++ allows for fast fitting and prediction for high-dimensional data and large sample sizes.
}

\Plainkeywords{AddiVortes, R, Ensemble Model}

\Address{
  Andrew Iskauskas\\
  Department of Mathematical Sciences\\
  Mathematical Sciences \& Computing Science Building\\
  Durham University\\
  Upper Mountjoy Campus\\
  Stockton Road\\
  Durham DH1 3LE \\
  E-mail: \email{andrew.iskauskas@durham.ac.uk}\\ 
}

\graphicspath{{images/}}

\begin{document}

\section{Introduction}

In many modelling tasks, the primary aim is to fit a conditional expectation function $f\in\mathcal{F}$ that describes a functional relationship between a variable $Y$ to a (sub)set of covariates $\vect{x}$, via
$$E[Y\vert f, \vect{x}]=f(\vect{x}).$$
While it may be theoretically possible to find a suitable $f$ for a given application, determining such a function may be very difficult. Instead, one may consider a succession of multiple such models drawn from the candidate function space $\mathcal{F}$, whose individual suitability may not be exceptional but whose combination provides high predictive power. This idea of aggregating multiple small, weaker, models to produce an \emph{ensemble model} is now common in the statistical literature: for example bagging \citep{breiman1996bagging}, boosting \citep{freund1997decision}, and random forests \citep{breiman2001random}. More recently, Bayesian Additive Regression Trees (BART) \citep{chipman2010bart} and its offshoots (for example, softBART \citep{linero2018bayesian} and flexBART \citep{deshpande2025flexbart}) has leveraged decision trees to produce ensemble models, and is well-suited to capturing main effects, nonlinearities and interactions between covariates; with suitable regularisation priors, one can ensure that no single model has undue influence over the final ensemble prediction and limit the complexity of an individual decision tree.

In a similar spirit, AddiVortes uses ensemble models based on Voronoi tessellations \citep{voronoi1908nouvelles} rather than regression trees. The use of tessellations on the covariate space, defined by the centres of the Voronoi cells and assigning cell membership via simple distance rules, allows non-trivial (for example, non axis-aligned) splits in the covariate space to be represented in a natural fashion, without increasing complexity or reducing interpretability of the sub-models. Moreover, the model aggregation and backfitting process is broadly independent of the choice of membership `rule' (corresponding to the choice of metric on the covariate space): one may consider distances between non-Euclidean, categorical, or even distributional covariates natively without modifications to the algorithmic structure.

The structure of the paper is as follows. Section~\ref{sec:review} reviews the mathematical fundamentals of the AddiVortes framework. Section~\ref{sec:addivortes} describes the \proglang{R} implementation, the main functionality of fitting an \pkg{AddiVortes} object to data, making predictions, and benchmarking results. Section~\ref{sec:variants} discusses some implemented variants of \pkg{AddiVortes} that leverage the flexibility of the framework: namely, applications to classification and non-Euclidean (including categorical) covariates. Finally, we conclude and outline extensions to the framework in Section~\ref{sec:conclude}.

\section{Review of the AddiVortes Framework}\label{sec:review}

AddiVortes, as introduced in \cite{stone2025addivortes}, estimates a regression function by an additive ensemble of Voronoi tessellations. A prior on the number of active covariates and on the number of cells keeps any one tessellation from dominating the sum. We fit the ensemble by Bayesian backfitting. In this section, we summarise the structure of the AddiVortes framework, including the tessellations, the priors, and the sampler.

\subsection{Voronoi Tessellation Additive Ensembles}

A Voronoi tessellation partitions a metric space $(\mathcal{S},d)$ such that, given $b$ centres $\bm{M}=\{c_1, \ldots, c_b\}$, each cell $V_i$ contains all points closest to its centre $c_i$,

\[V_i = \{\bm{x} \in \mathcal{S} : d(\bm{x}, c_i) \leq d(\bm{x}, c_j) \text{ for all } j \neq i\}.\]

\begin{figure}[!ht]
\centering
\begin{tikzpicture}[line width = 1.5pt, scale = 0.8]

    \fill[blue!10] (10, 1) -- (14.5, {13/4}) -- (12, 6) -- (10, 6);
    \fill[red!10] (14.5, {13/4}) -- (12, 6) -- (14, 7.75) -- (16, 7) -- (16, 4);
    \fill[green!10] (14, 7.75) -- (13, 10.5) -- (16, 12) -- (16, 7);
    \fill[orange!10] (10, 6) -- (10, 9) -- (13, 10.5) -- (14, 7.75) -- (12, 6);
    \fill (12, 8) circle[radius=2pt] node[below, rotate = 30] {$c_{11}$};
    \fill (15, 9) circle[radius=2pt] node[below, rotate = 30] {$c_{21}$};
    \fill (12, 4) circle[radius=2pt] node[below, rotate = 30] {$c_{31}$};
    \fill (14, 6) circle[radius=2pt] node[below, rotate = 30] {$c_{41}$};
    \draw [line width = 1pt] (14.5, {13/4}) -- (12, 6) -- (10, 6);
    \draw [line width = 1pt] (12, 6) -- (14, 7.75) -- (16, 7);
    \draw [line width = 1pt] (14, 7.75) -- (13, 10.5);

    \fill[blue!10] (9, 1) -- (10, 1.5) -- (10, 3.5) -- (9, 3);
    \fill[red!10] (9, 3) -- (10, 3.5) -- (10, 7) -- (9, 8);
    \fill[orange!10] (10, 7) -- (9, 8) -- (9, 9) -- (14, 11.5) -- (13.5, 10.75) -- (10, 9);
    \fill[green!10] (13.5, 10.75) -- (14, 11.5) -- (15, 12) -- (15, 11.5);
    \draw [line width = 1pt] (9, 3) -- (10, 3.5);
    \draw [line width = 1pt] (9, 8) -- (10, 7);
    \draw [line width = 1pt] (13.5, 10.75) -- (14, 11.5);
    \fill[blue!10] (8, 5.5) -- (9, 5) -- (9, 1.5) -- (8, 1);
    \fill[orange!10] (8, 5.5) -- (9, 5) -- (9, 9) -- (11, 10) -- (11, 10.5) -- (8, 9);
    \fill[red!10] (11, 10) -- (11, 10.5) -- (14, 12) -- (14, 11.5);
    \draw [line width = 1pt] (11, 10) -- (11, 10.5);
    \draw [line width = 1pt] (9, 5) -- (8, 5.5);

    \fill[red!10] (1, 1) -- (5, 3) -- (1, 5.75);
    \fill[blue!10] (5, 3) -- (6.5, 3.75) -- (4.5, 8) -- (1, 5.75);
    \fill[orange!10] (1, 5.75) -- (1, 9) -- (7, 12) -- (7, 11.5) -- (4.5, 8);
    \fill[green!10] (7, 11.5) -- (7, 4) -- (6.5, 3.75) -- (4.5, 8);
    \fill (2, 3) circle[radius = 2pt] node[below, rotate = 30] {$c_{4m}$};
    \fill (4, 6) circle[radius = 2pt] node[below, rotate = 30] {$c_{3m}$};
    \fill (3, 9) circle[radius = 2pt] node[below, rotate = 30] {$c_{1m}$};
    \fill (6, 7) circle[radius = 2pt] node[below, rotate = 30] {$c_{2m}$};
    \draw [line width = 1pt] (5, 3) -- (1, 5.75) -- (4.5, 8) -- (6.5, 3.75);
    \draw [line width = 1pt] (4.5, 8) -- (7, 11.5);

    \draw (10, 1) -- (16, 4) -- (16, 12) -- (10, 9) -- (10, 1);
    \draw (10, 1.5) -- (9, 1) -- (9, 9) -- (15,12) -- (15, 11.5);
    \draw (9, 1.5) -- (8, 1) -- (8, 9) -- (14, 12) -- (14, 11.5);
    \draw (1, 1) -- (7, 4) -- (7, 12) -- (1, 9) -- (1, 1);
    \draw[dotted] (1, 1) -- (8, 1);
    \draw[dotted] (1,9) -- (8,9);
    \draw[dotted] (7, 12) -- (14, 12);
    \draw[dotted] (7, 4) -- (8, 4);
    \draw[dotted] (1.5, 0.75) -- (7.5, 0.75);
    \node at (1, 1)[below] {$T_m$};
    \node at (8, 1)[below] {$T_3$};
    \node at (9, 1)[below] {$T_2$};
    \node at (10, 1)[below] {$T_1$};

    \draw[<-] (14, 4.5) -- (17, 4.5) node[right] {$\vect{x}^*$};
    \filldraw[fill = red, draw = red] (14, 4.5) circle (1pt) node[above right, rotate = 30] {$g(\vect{x}^*; T_1,\vect{M}_1)=\mu_{41}$};
    \draw[->] (8, 4.5) -- (5.5, 4.5);
    \filldraw[fill = red, draw = red] (5.5, 4.5) circle (1pt) node[above, rotate = 30] {$g(\vect{x}^*; T_m, \vect{M}_m)=\mu_{3m}$};
\end{tikzpicture}
\caption{An illustration of the additive ensemble structure within AddiVortes, acting on a $2$~dimensional space $\mathcal{S}$. Given $m$ tessellations on $\mathcal{S}$, and a new collection of covariates $\vect{x}^*$ at which to predict, the Voronoi cell containing $\vect{x}^*$ is identified for each tessellation $(T_j, \vect{M}_j)$ and the respective (constant) prediction $g(\vect{x}; T_j, \vect{M}_j)$ is assigned. Once the assignation is performed for all $m$ tessellations, the prediction at point $\vect{x}^*$ is calculated by summing the single-tessellation predictions.}
\label{fig:voronoidiagram}
\end{figure}
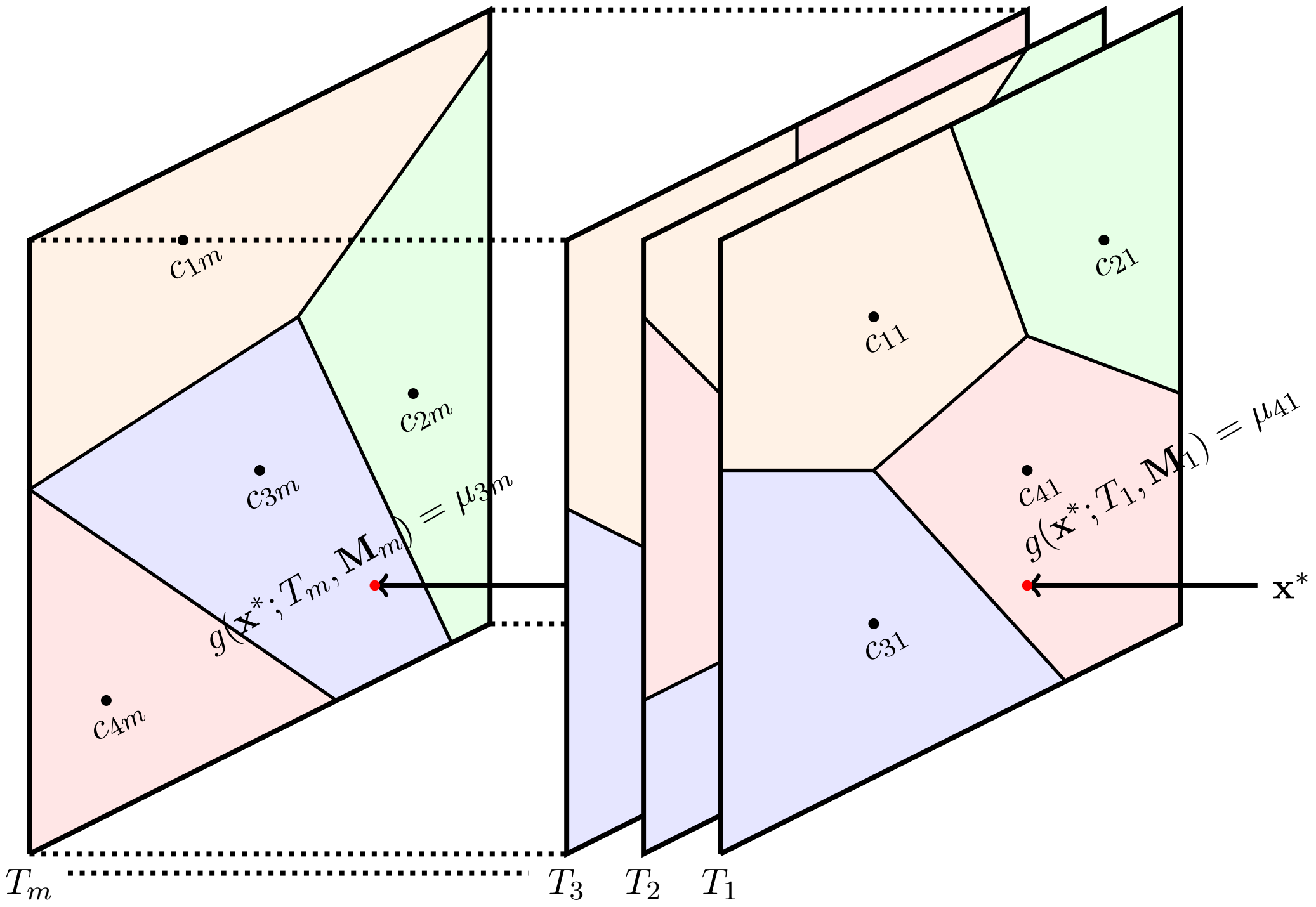

AddiVortes employs an additive ensemble of $m$ such tessellations: a schematic of such an ensemble for four-centred tessellations is shown in Figure~\ref{fig:voronoidiagram}. The structure of the $j^{\mathrm{th}}$ tessellation, denoted by $T_j$, is determined by a subset of covariates and the corresponding centre coordinates. Each of the $b_j$ cells are assigned a constant output parameter $\mu_{ij} \in \mathbb{R}$, comprising the set $\bm{M}_j=\{\mu_{1j},\ldots,\mu_{b_{j}j}\}$. The model estimates the overall expectation by summing the individual tessellation outputs $g(\bm{x}\vert{}T_j,\bm{M}_j)$,

\[Y = \sum_{j=1}^m g(\bm{x}\vert{}T_j,\bm{M}_j) + \varepsilon, \quad \varepsilon \sim \mathcal{N}(0,\sigma^2).\]

This sum-of-tessellations structure allows AddiVortes to capture both main and interaction effects naturally, while each individual tessellation maintains a simple, interpretable, structure.

\subsection{Regularisation priors}\label{subsec:priors}

The AddiVortes framework assumes independence of components and the global error variance \emph{a priori} and further assumes that the cell outputs are conditionally independent within each tessellation. This allows the joint prior to be factorised as
\[
\pi\left(
\bigl\{(T_j,\boldsymbol{M}_j)\bigr\}_{j=1}^{m},
\sigma^2
\right)
=
\left\{
\prod_{j=1}^{m}
\pi(\boldsymbol{M}_j\mid T_j)\pi(T_j)
\right\}
\pi(\sigma^2),
\qquad
\pi(\boldsymbol{M}_j\mid T_j)
=
\prod_{i=1}^{b_j}\pi(\mu_{ij}\mid T_j).
\]

Priors for the sum-of-tessellations parameters $
\bigl\{(T_j,\boldsymbol{M}_j)\bigr\}_{j=1}^{m}$
and $\sigma^2 $
are chosen to favour simpler configurations with fewer active covariates and cell centres. This regularisation prevents any individual tessellation from dominating the ensemble, thereby limiting over-fitting while preserving computational efficiency.

For each structure \(T_j\), complexity is controlled through
\[
d_j-1\sim\operatorname{Binomial}\left(p-1,\frac{\Omega}{p}\right),
\qquad
b_j-1\sim\operatorname{Poisson}(\lambda_c),
\]
where \(d_j\) and \(b_j\) denote the numbers of active covariates and cell centres, and \(\Omega\) is the value of \code{expectedDims}. The default is \(\Omega=\min(3,p)\), so the inclusion probability is \(\Omega/p\). Conditional on the selected dimensions, the centre coordinates satisfy
\[
c_{ij\ell}\sim\mathcal{N}(0,\sigma_c^2),
\qquad
i=1,\ldots,b_j,
\quad
\ell\in D_j,
\]
which assigns decreasing prior probability to centres located far outside the scaled covariate range.

The cell outputs are assigned the conjugate normal prior
\[
\mu_{ij}\mid T_j
\sim
\mathcal{N}(0,\sigma_\mu^2),
\qquad
\sigma_\mu=\frac{0.5}{k\sqrt{m}}.
\]
Increasing either \(m\) or \(k\) strengthens shrinkage towards zero, ensuring that each tessellation behaves as a weak learner.

Finally, the residual variance is assigned the scaled inverse chi-square prior

\[
\sigma^2
\sim
\frac{\nu\lambda}{\chi_\nu^2},\]

where the hyperparameters \((\nu,\lambda)\) are calibrated using a rough data-based overestimate of the residual standard deviation. This calibration provides an appropriate balance between prior concentration and dispersion.

\subsection{MCMC backfitting algorithm}\label{sec:MCMCbackfitting}

AddiVortes extracts the posterior distribution of the ensemble parameters via an MCMC backfitting algorithm. The Gibbs sampler sequentially updates each of the $m$ tessellations conditional on the global variance $\sigma$ and the partial residuals $\bm{R}_j$, which isolate the variation unexplained by the remaining $m-1$ tessellations. This effectively reduces the conditional update of the $j^{\mathrm{th}}$ component to drawing from $(T_j, \bm{M}_j) \mid \bm{R}_j, \sigma$.

By employing a conjugate prior for the cell outputs $\bm{M}_j$, the marginal posterior $\pi(T_j \mid \bm{R}_j, \sigma)$ can be obtained in closed form up to a normalising constant,
\[\pi(T_j \mid \bm{R}_j , \sigma) \propto \pi(T_j ) \int \pi(\bm{R}_j \mid \bm{M}_j , T_j , \sigma)\pi(\bm{M}_j \mid T_j , \sigma) \, d\bm{M}_j.\]
This marginalisation permits a highly efficient two-step sampling procedure that circumvents the need for complex reversible jump MCMC techniques.

During this sampling procedure, the tessellation structure $T_j$ is first updated using a Metropolis–Hastings step, which proposes modifications on the tessellation structure itself: adding or removing cell centres and covariates, perturbing cell centres, or swapping active covariates within the tessellation. Then the cell outputs $\bm{M}_j$ are drawn directly from their independent normal full conditionals. Following the tessellation updates, the global variance $\sigma^2$ is sampled from its inverse gamma conditional distribution.

Finally, by collecting post-burn-in draws from this chain, one obtains an approximate posterior sample of the sum-of-tessellations function. This collection of draws allows for robust point estimation and comprehensive uncertainty quantification for the underlying model.

\section[Fundamentals]{The \pkg{AddiVortes} package}\label{sec:addivortes}

In this Section, we demonstrate the features of the \pkg{AddiVortes} package via the \proglang{R} implementation. All code demonstrated here can be found in the Supplementary Material.

\pkg{AddiVortes} is available from the Comprehensive \proglang{R} Archive Network (CRAN) at \url{https://CRAN.R-project.org/package=AddiVortes} and can be installed and loaded in the usual manner:\footnote{The development version of the package is located on GitHub (\url{https://github.com/johnpaulgosling/AddiVortes}); results generated here used v1.0.4.}
\begin{CodeInput}
R> install.packages("AddiVortes")
R> library(AddiVortes)
\end{CodeInput}

The package contains a collection of vignettes which describe some of the package features in depth, for example,
\begin{CodeInput}
R> vignette("introduction", package = "AddiVortes")
\end{CodeInput}
and can be used to supplement the examples presented here.

\subsection{Setup}

\subsubsection{Fitting AddiVortes to Data}
The primary object is called via the \code{AddiVortes()} function, which has two required arguments: a vector of output values \code{y}, and the corresponding matrix of covariates \code{x}. This function performs the relevant transformations on the data, establishes the prior structure, performs the MCMC backfitting, and returns an object with the posterior draws for tessellation structure.

\begin{CodeInput}
R> AddiVortes(y, x, ...)
\end{CodeInput}

We demonstrate this using the Boston dataset \citep{harrison1978hedonic}, included within the package as \code{Boston}.
\begin{CodeChunk}
\begin{CodeInput}
R> X_Boston <- as.matrix(Boston[,1:13])
R> Y_Boston <- as.numeric(Boston[,14])
R> n_Boston <- length(Y_Boston)
R> sample_Boston <- sort(sample.int(n_Boston, 5*n_Boston/6))
R> X_train_B <- X_Boston[sample_Boston,]
R> X_test_B <- X_Boston[-sample_Boston,]
R> Y_train_B <- Y_Boston[sample_Boston]
R> Y_test_B <- Y_Boston[-sample_Boston]
R> fit_Boston <- AddiVortes(x = X_train_B, y = Y_train_B)
\end{CodeInput}
\end{CodeChunk}
The output during fitting provides a summary of the training data, including the dimensionality and structure of the covariate space and the number of observations, as well as the model structure (number of tessellations, burn-in length, and MCMC chain length). Once fitted, one can investigate further via a call to \code{fit_Boston}.
\begin{CodeChunk}
\begin{CodeInput}
R> fit_Boston
\end{CodeInput}
\begin{CodeOutput}
AddiVortes Model
================

Model Formula:
Y ~ f(X1, X2, X3, X4, X5, X6, X7, X8, X9, X10, X11, X12, X13) 
where f(.) is represented by additive Voronoi tessellations

Model Information:
Number of covariates:      13 
Number of tessellations:   200 
Posterior samples:         1500 
In-sample RMSE:            0.9612 

Covariate Scaling:
 Covariate   Centre    Range
        X1  44.4913  88.9699
       <... 11 more rows ...>
       X13  19.8500  36.2400

Output Scaling:
Centre:  27.5 
Range:   45 

Tessellation Statistics (from first  5  samples):
Average cells per tessellation:  3.2 
Range of cells per tessellation: [ 1 ,  7 ]
\end{CodeOutput}
\end{CodeChunk}

\subsubsection{Prediction}
\begin{figure}[!h]
\centering
\includegraphics[width=0.9\textwidth]{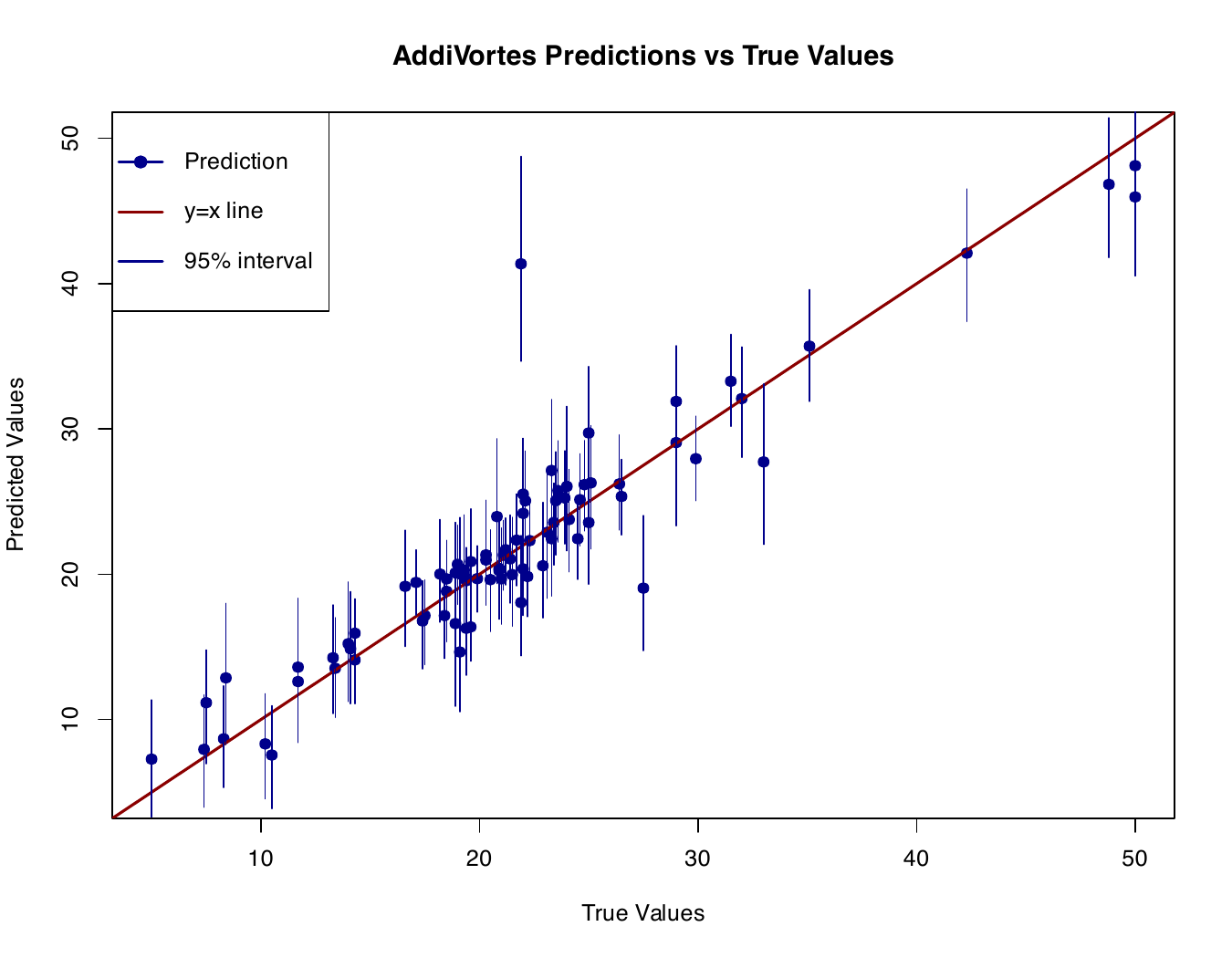}
\caption{Plotted output of the \code{Boston} predictions and corresponding $95\%$ intervals ($y$-axis), against the true values ($x$-axis), applied to the hold-out set. Each prediction is indicated by a blue point with vertical line providing the $95\%$ posterior interval; these predictions are superimposed on a red line indicating exact correspondence between true and predicted values.}
\label{fig:predBoston}
\end{figure}

Given a fitted \code{AddiVortes} object, the natural application is to make predictions at other points in the covariate space. We apply this to the held-out dataset from \code{Boston} and use the helper function \code{plot_preds()} (included in the Supplementary Material) to visualise the performance. The output is shown in Figure~\ref{fig:predBoston}.
\begin{CodeChunk}
\begin{CodeInput}
R> predict_Boston <- predict(fit_Boston, X_test_B)
R> round(predict_Boston, digits = 3)
\end{CodeInput}
\begin{CodeOutput}
 [1] 31.392 32.097 19.145 17.403 21.403 14.830 13.594 21.319 18.804 20.711
<... 7 more rows ...>
[81] 24.316 17.715 20.537 24.042 20.159
\end{CodeOutput}
\end{CodeChunk}

\begin{CodeChunk}
\begin{CodeInput}
R> plot_preds(fit_Boston, X_test_B, Y_test_B)
\end{CodeInput}
\begin{CodeOutput}
Generating predictions for 85 observations using 1500 posterior samples...
Predict [========================================] 100%  1500/1500
Done.
\end{CodeOutput}
\end{CodeChunk}

\subsubsection{AddiVortes Parameters}

Aside from prior specification for the model parameters, there are other hyperparameter specifications that can be provided to the \code{AddiVortes} object. The full list of arguments to the \code{AddiVortes} function call is as follows:

\begin{CodeChunk}
\begin{CodeInput}
AddiVortes(y, x, m = 200, totalMCMCIter = 2000, mcmcBurnIn = 500,
  sigmaDf = 6, sigmaQuantile = 0.85, meanScale = 3, centreProposalSd = 0.8,
  expectedDims = min(3, ncol(x)), centreRate = 5, initialSigma = "Linear",
  thinning = 1, metric = "E", members = NULL,
  catScaling = 1, catOnehot = TRUE, eskinWeight = 1,
  showProgress = interactive()
)
\end{CodeInput}
\end{CodeChunk}

The arguments \code{sigmaDf}, \code{sigmaQuantile}, \code{meanScale}, \code{centreProposalSd}, \code{expectedDims}, and \code{centreRate} determine the hyperparameters for the prior specification described in Section~\ref{subsec:priors}\footnote{Note that the default cell-count prior rate, \code{centreRate}, is $5$ rather than the value of $25$ originally reported in \cite{stone2025addivortes}.}. Arguments \code{totalMCMCIter} and \code{mcmcBurnIn} control the backfitting chain length and number of iterations to discard as burn-in, respectively\footnote{Note that the length of the chain after burn-in is \code{totalMCMCIter-mcmcBurnIn}, not simply \code{totalMCMCIter}.}; \code{m} determines the number of individual tessellations $T_j$ to incorporate. Other arguments correspond to how non-Euclidean and categorical covariates are handled, which we revisit in Section~\ref{subsec:noneuc}.

We can modify any of these arguments: for instance, increasing \code{centreRate} and decreasing \code{expectedDims}, \emph{a priori} favouring lower-dimensional tessellations with more Voronoi cells:

\begin{CodeChunk}
\begin{CodeInput}
R> fit_Boston_mod <- AddiVortes(
     x = X_train_B,
     y = Y_train_B,
     totalMCMCIter = 2500,
     mcmcBurnIn = 250,
     centreRate = 10,
     expectedDims = 1
   )
\end{CodeInput}
\end{CodeChunk}

We can verify that the results accord with our expectations via direct calls to the quantities stored within the fitted \code{AddiVortes} objects; namely \code{posteriorDim} and \code{posteriorTess}.

\begin{CodeChunk}
\begin{CodeInput}
R> # Comparing the posterior number of covariates in tessellations
R> mean(sapply(fit_Boston$posteriorDim, function(x) mean(sapply(x, length))))
R> mean(sapply(fit_Boston_mod$posteriorDim, function(x) mean(sapply(x, length)))) 
\end{CodeInput}
\begin{CodeOutput}
[1] 3.88817
[1] 1.880164
\end{CodeOutput}
\begin{CodeInput}
R> # Comparing the posterior number of centres
R> mean(sapply(fit_Boston$posteriorTess, function(x) mean(sapply(x, nrow))))
R> mean(sapply(fit_Boston_mod$posteriorTess, function(x) mean(sapply(x, nrow))))
\end{CodeInput}
\begin{CodeOutput}
[1] 3.106577 
[1] 4.595398
\end{CodeOutput}
\end{CodeChunk}

\subsection{Posterior Analysis}

\begin{figure}[!h]
\centering
\includegraphics[width=0.8\textwidth]{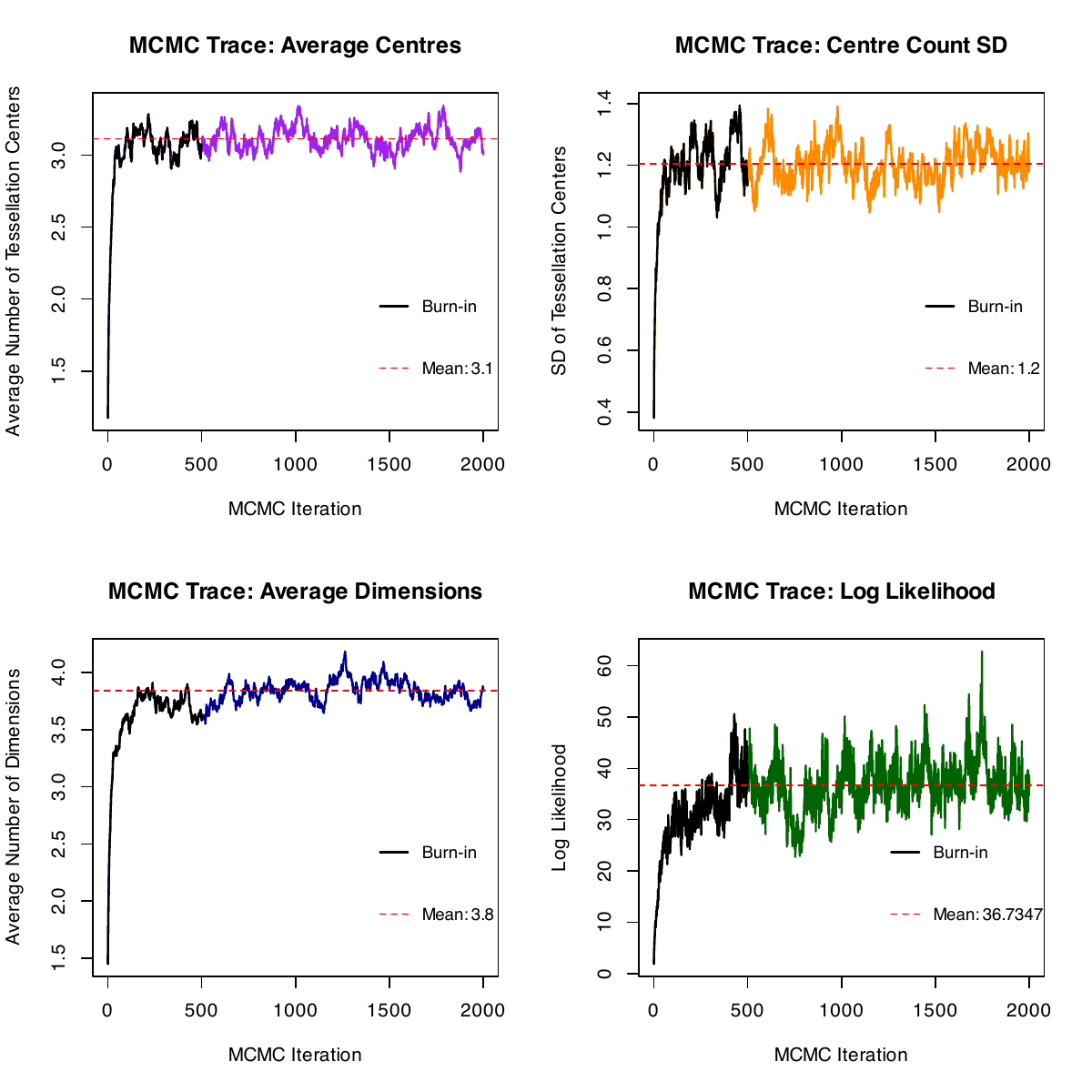}
\caption{Trace plots of the \code{Boston} fit, comprising (from top-left to bottom-right) average number of centres per tessellation; the standard deviation of number of centres; the average number of covariates used per tessellation, and the log likelihood.}
\label{fig:traceplot}
\end{figure}

As shown in the previous code chunk, one may interrogate the \code{AddiVortes} result further via calls to the \code{addiVortes} object fields: these include the collection of posterior tessellations \code{posteriorTess}, posterior covariates in each tessellation \code{posteriorDim}, predictions \code{posteriorPred}, and MCMC trace statistics \code{traceStats}. In particular, the latter of these is used to assess convergence and mixing via the \code{traceplots()} function, as shown in Figure~\ref{fig:traceplot}.

\begin{CodeInput}
R> traceplots(fit_Boston)
\end{CodeInput}

These plots allow an at-a-glance assessment of convergence, via (from top-left to bottom-right) consideration of the evolution of the average number of Voronoi cells and the corresponding standard deviation for the cell count; the average number of covariates included within each tessellation, and the log-likelihood trace. As with all quantities, the statistics used to generate these plots can be accessed directly for further interrogation via \code{fit_Boston$traceStats}.

\subsection{Code Architecture and Comparison to Other Methods}\label{subsec:compare}
\begin{figure}[!ht]
\centering
\begin{tikzpicture}
    \node (data) at (1, 11) {\textbf{Data}};
    \node[draw] (addi) at (1, 10) {\code{AddiVortes()}}; 
    \node[draw, ellipse, fill = blue!10] (addicpp) at (1, 8) {\code{addi_vortes_cpp()}};
    \node[draw, align=center, ellipse, fill = blue!10] (mcmc) at (1,5) {\code{propose_internal()}\\ \code{calc_distance()} \\ \code{calculate_residuals()} \\ \vdots};
    \node[draw] (newaddi) at (7,5) {\code{new_AddiVortes()}};
    \node (input) at (11, 11) {\textbf{New Input}};
    \node[draw] (addipred) at (11, 10) {\code{predict.AddiVortes()}};
    \node[draw] (cellind) at (11, 8) {\code{cellIndices()}};
    \node[draw, ellipse, fill = blue!10] (knncpp) at (11, 6) {\code{knn_index()}};
    \node (output) at (11, 4) {\textbf{Predictions}};
    \draw[->] (data) -- (addi);
    \draw[->] (addi) -- (addicpp);
    \draw[->] (addicpp) -- (mcmc);
    \draw[->] (mcmc) -- (newaddi);
    \draw[->] (newaddi) -- (7, 10) -- (addipred);
    \draw[->] (input) -- (addipred);
    \draw[->] (addipred) -- (cellind);
    \draw[->] (cellind) -- (knncpp);
    \draw[->] (knncpp) -- (output);
\end{tikzpicture}
\caption{A schematic of the \pkg{AddiVortes} package structure. Functions implemented in \proglang{R} are contained within boxes; those implemented in \proglang{C++} are contained in blue circles. User input and output are in bold. Those functions not directly involved in training and prediction (for example, \code{AddiVortes.print()}) are not included.}
\label{fig:addistruct}
\end{figure}
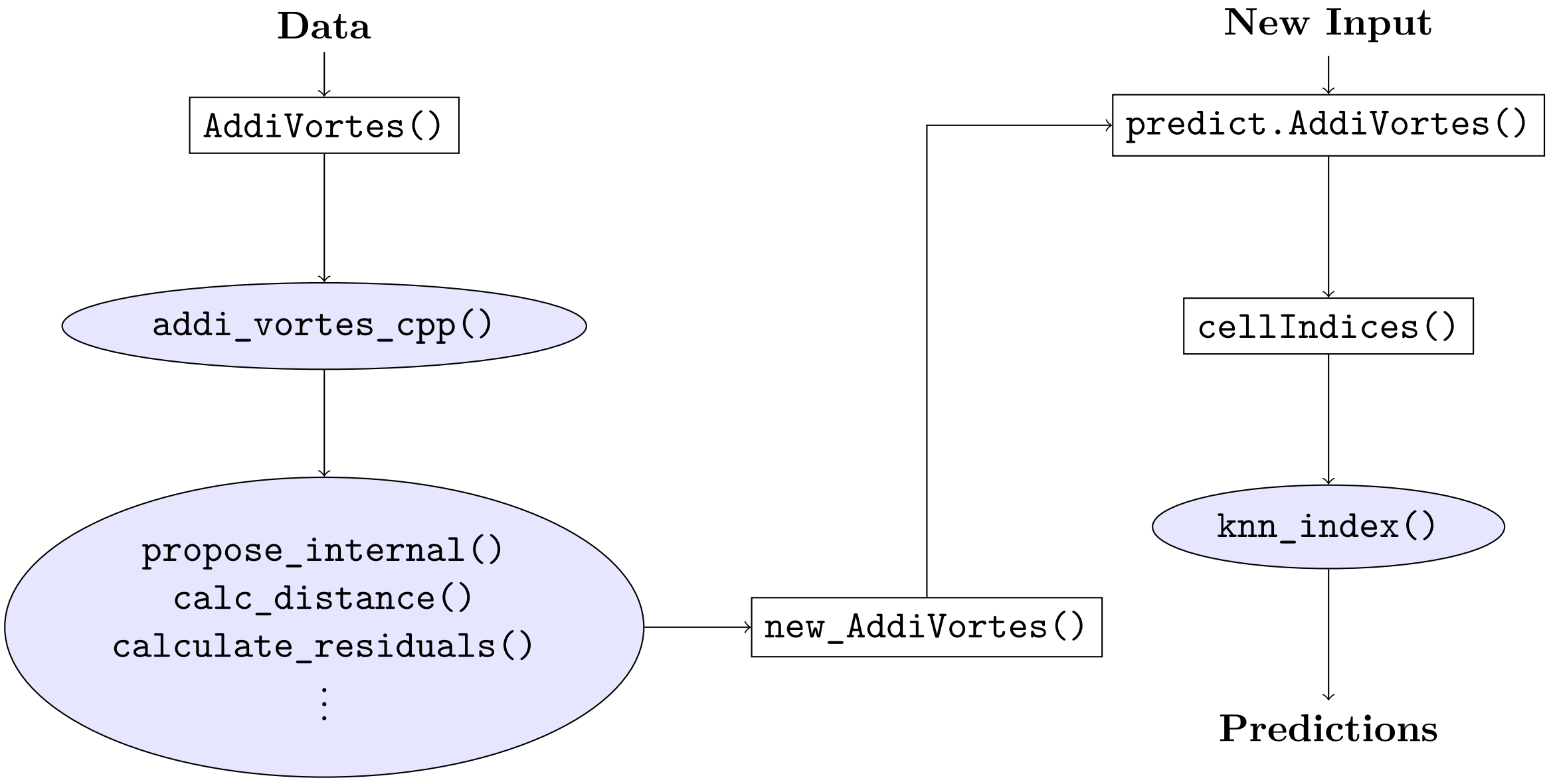

As noted in Section~\ref{sec:addivortes}, the process of fitting an \pkg{AddiVortes} model to data comprises multiple stages: generation of Voronoi tessellations, calculation of cell membership, and MCMC backfitting and evolution of the candidate tessellations. The main computational bottleneck in these stages is typically the backfitting process, which in turn requires evaluation of cell membership for all covariate sets in the training dataset. The \pkg{AddiVortes} package has been designed to ameliorate this computational expense, by implementing the backfitting and membership assignation steps in \proglang{C++}, with the front-end \proglang{R} functions acting as input validation, sanitisation, and a user-friendly wrapper for the main algorithmic structure. Figure~\ref{fig:addistruct} gives an overview of the main functions within the package and an indication of the progress from training data to prediction.

This structure leverages the efficiency of \proglang{C++} for the computationally expensive aspects of the computation while allowing an intuitive and accessible interface for training and prediction via two principal \proglang{R} functions.

We conclude this section by comparing the performance of \pkg{AddiVortes} against other established ensemble methods: namely, random forests via the \pkg{randomForest} package \citep{liaw2002classification} and Bayesian Additive Regression Trees via the \pkg{flexBART} package \citep{deshpande2025flexbart}. All calls to \code{randomForest()} were initialised with default parameters (so that each forest contains $500$ trees); both \code{AddiVortes()} and \code{flexBART()} were initialised with $200$ tessellations/trees respectively, a burn-in of $5{,}000$ iterations, and $5{,}000$ retained draws. Timings were determined using the \pkg{microbenchmark} \proglang{R} package \citep{rMicroBench} with $20$ iterations per fitting method. The datasets for comparison were drawn from a variety of sources, with varying dimensionality and dataset size; more details  about each dataset can be found in Appendix~\ref{app:data}. The same training data is provided to each of the methods and does not change over iterations of the fitting process within \pkg{microbenchmark}. The results are summarised in Table~\ref{tab:bench}.

\begin{table}[!h]
\centering
\begin{tabular}{lrrcccccc}
\toprule
\multirow{2}{*}{Dataset} & \multirow{2}{*}{$n$} & \multirow{2}{*}{$P$} & \multicolumn{3}{c}{SMSE\%} & \multicolumn{3}{c}{Time (s)} \\
\cmidrule(lr){4-6} \cmidrule(lr){7-9}
& & & \pkg{AV} & \pkg{BART} & \pkg{RF} & \pkg{AV} & \pkg{BART} & \pkg{RF} \\
\midrule
mcycle         & 133  & 1  & \textbf{19.5}*  & 20.0            & 20.8           & 3.7   & 10.6  & 0.0 \\
Hitters        & 263  & 16 & \textbf{30.5}*  & 31.3            & 35.6           & 9.2   & 17.3  & 0.2 \\
midwest        & 437  & 23 & 0.67            & \textbf{0.66}*  & 4.11           & 13.1  & 25.4  & 0.4 \\
Boston         & 506  & 11 & \textbf{12.7}*  & 14.3            & 17.4           & 16.8  & 28.3  & 0.3 \\
Crime          & 630  & 8  & 11.8            & \textbf{8.91}*  & 16.0           & 18.9  & 33.5  & 0.3 \\
quakes         & 1000 & 4  & \textbf{16.4}*  & \textbf{16.4}*  & 18.4           & 29.2  & 50.5  & 0.4 \\
Weekly         & 1089 & 6  & \textbf{109.8}* & 112.3           & 112.0          & 31.6  & 54.9  & 0.8 \\
EuStockMarkets & 1860 & 3  & 0.33            & 0.57            & \textbf{0.31}* & 44.3  & 88.6  & 1.1 \\
Ames           & 2930 & 34 & 9.20            & \textbf{8.06}*  & 9.47           & 91.2  & 137.4 & 4.6 \\
abalone        & 4177 & 7  & \textbf{41.2}*  & 43.6            & 42.8           & 117.3 & 195.7 & 4.0 \\
txhousing      & 7168 & 5  & 94.9            & 95.7            & \textbf{93.9}* & 202.8 & 342.3 & 9.8 \\
\bottomrule
\end{tabular}
\caption{Comparison of predictive accuracy and speed for \pkg{AddiVortes} (AV), \pkg{flexBART} (BART), and \pkg{randomForest} (RF). Predictive accuracy is calculated using standardised mean-squared-error and expressed as a percentage; timings are derived from $20$ repeats of the fitting process and the mean time is recorded. Datasets used in this benchmarking are presented in ascending number of observations; in each case, $\frac{5}{6}$ of the observations are used to train and the remainder used as a hold-out set.}
\label{tab:bench}
\end{table}

\pkg{AddiVortes} attains the lowest or joint-lowest SMSE on 6 of the 11 data sets. Against \pkg{flexBART}, the mean run time is consistently shorter, with the mean run time for \pkg{flexBART} ranging between $1.5$ and $3$ times that of \pkg{AddiVortes}. \pkg{randomForest} is faster on every data set in the table, at the cost of having no automatic appreciation of fit uncertainty and generally worse predictive performance.

\section{AddiVortes Variants}\label{sec:variants}

The flexible structure of the AddiVortes framework allows a number of extensions that are not readily accommodated into other frameworks, such as BART. In this section, we detail two such implemented extensions: AddiVortes for Classification and native handling of non-Euclidean (including categorical) covariates.

\subsection{Classification}

Ensemble Voronoi tessellations can be used to perform classification tasks, as described in \cite{stone2025binary}. For a binary response variable $Y$, taking values $0$ or $1$ and covariates $x\in \mathbb{R}^p$, the model estimates $p(x)=P[Y=1\vert x]$, and links this to a Voronoi ensemble via a probit model so that

\[
p(x)=\Phi\left[\sum_{j=1}^m g(x; T_j, \mathbf{M}_j)\right]
\]

where $g(\cdot)$ are the Voronoi tessellations. Where the classification problem is multinomial with $K$ classes, $K-1$ latent binary models are fitted (with the first level being the reference class), and the classification problem selects the class for each prediction with the highest probability.

Using \pkg{AddiVortes} for classification requires minimal modification from the continuous response applications described above, though there are fewer hyperparameter priors that are user-specified: in particular, the residual variance $\sigma$ is fixed at $1$, so those parameters that control the $\sigma$ prior (\code{initialSigma}, \code{sigmaDf}, and \code{sigmaQuantile}) are ignored.

We demonstrate \code{AddiVortes} applied to a simple test model, with $90$ observations on three levels (``low'', ``mid'', and ``high''), with two continuous covariates.

\begin{CodeChunk}
\begin{CodeInput}
R> n3 <- 90
R> x3 <- data.frame(
     x1 = rnorm(n3),
     x2 = rnorm(n3)
   )
R> y3 <- cut(x3$x1, breaks = c(-Inf, -0.5, 0.5, Inf),
             labels = c("low", "mid", "high"))

R> fit_multi <- AddiVortes(
     y3, x3,
     m = 200,
     totalMCMCIter = 2000,
     mcmcBurnIn = 500
   )
\end{CodeInput}
\begin{CodeOutput}
Fitting AddiVortes model to input data...
Covariate summary: 2 continuous.

Input dimensions: 90 observations, 2 covariates
Model configuration: 400 tessellations (200 per latent, 2 latents),
2000 total iterations (500 burn-in)
Task: multinomial classification with classes low, mid, high

Running MCMC...
MCMC [========================================] 100%  2000/2000
Done.
\end{CodeOutput}
\begin{CodeInput}
R> fit_multi$task
R> fit_multi$nLatents
R> fit_multi$inSampleAccuracy
\end{CodeInput}
\begin{CodeOutput}
[1] "multinomial"
[1] 2
[1] 0.9444444
\end{CodeOutput}
\end{CodeChunk}

Obtaining predictions from this model can be achieved in two ways: specifying \code{"response"} within predict returns an $n\times K$ matrix of class probabilities $P$; specifying \code{"class"} returns a class assignation for each of $n$ observations, corresponding to the largest predicted probability.

\begin{CodeChunk}
\begin{CodeInput}
R> p3 <- predict(fit_multi, x3, type = "response", showProgress = FALSE)
R> cls3 <- predict(fit_multi, x3, type = "class", showProgress = FALSE)
table(predicted = cls3, observed = y3)
\end{CodeInput}
\begin{CodeOutput}
         observed
predicted low mid high
     low   18   0    0
     mid    3  40    2
     high   0   0   27
\end{CodeOutput}
\end{CodeChunk}

\subsection{Non-Euclidean Covariates}\label{subsec:noneuc}
We may note from Section~\ref{sec:addivortes} that the likelihood depends on the location of the tessellation centres only via the distance to the nearest Voronoi cell, in turn defined via the metric distance $d(\cdot, \cdot)$. Provided one can find a distance measure for covariate collections $\vect{x}_1$ and $\vect{x}_{2}$ with appropriate metric properties, then we are at liberty to replace the Euclidean distance with a more geometrically apposite choice without affecting the calculation of the likelihood and transition probabilities in the MCMC backfitting algorithm. This is in contrast to other approaches: for instance, creating random forests for intrinsically non-Euclidean data requires an overhaul of the splitting rules for the decision trees to create Fr\'echet random forests \citep{capitaine2024frechet}; an extension to BART that allows for covariates embedded in general manifolds is discussed in, e.g., \cite{luo2021bast} and requires substantial modification to the acceptance probabilities.

This can be seen via closer consideration of the Gibbs sampler for the tessellations $(T_j, \mathbf{M}_j)$. The conditional probability in the sequential sampling $\pi\left(T_j, \mathbf{M}_j\vert \{T_k, \mathbf{M}_k\}_{k\neq j}, \sigma, \vect{y}\right)$ relies on $\{T_k, \mathbf{M}_k\}_{k\neq j}, \vect{y}, X$ only via the residuals
$$\vect{R}_j = \vect{y} - \sum_{k\neq j} g(\vect{x}\vert T_k, \mathbf{M}_k).$$
Hence, the $m$ draws of $(T_j, \mathbf{M}_j)$ given data and other tessellations are equivalent to $m$ draws from $(T_j, \mathbf{M}_j)\vert \vect{R}_j,\sigma$, which in turn depends not on the choice of distance metric but only on the results thereof; that is, the classification of to which Voronoi cell the given data belong.

The same backfitting approach applies when the metric changes, because a proposal is accepted or rejected from the partial residuals, and those residuals depend on the metric only through cell membership. A metric that fits the covariates badly still inflates the residual variance.  Where data are defined on non-Euclidean spaces, such as intrinsically spherical covariates in global weather data \citep{ju2011voronoi} or where a natural encoding of covariates is non-Euclidean \citep{porcelli2025generative}, this flexibility in the AddiVortes approach allows the user to incorporate this structure without detriment to efficiency and convergence of the MCMC backfitting without affecting the inferential validity.

The above discussion also applies to categorical covariates. While ensemble inferential frameworks built on decision trees may incorporate categorical covariates in a way that they do not for general manifold embeddings, the existence of metrics for categorical data \citep{van2024general} guarantees that the AddiVortes framework can include categorical covariates naturally, without reparametrisations such as one-hot encoding.

\subsubsection{AddiVortes Implementation}
Covariates defined on a non-Euclidean space can be naturally included without significant changes to the structure. The \code{AddiVortes()} function takes a collection of optional arguments to encode the general structure of the covariate space:
\begin{itemize}
    \item \code{metric} A $p$-vector argument where the $i^\text{th}$ element corresponds to the embedding of the $i^\text{th}$ covariate: \code{"E"}, \code{"S"}, \code{"C"} corresponding to Euclidean, Spherical, and Categorical respectively.
    \item \code{members} Where it cannot be inferred from \code{metric}, the corresponding $p$-vector that indicates to which space the covariate belongs. This has particular relevance when (a subset of) the space is composed of the outer product of $n$-spheres.
    \item \code{catScaling, catOnehot, eskinWeight} \code{catOnehot} selects one-hot encoding of categorical covariates, which is the default. \code{catScaling} is the numeric level of the resulting indicators. \code{eskinWeight} supplies the mismatch weights used when \code{catOnehot = FALSE}.
\end{itemize}

To demonstrate these features, we use a synthetic `model' defined on covariate space $\mathbb{R}^4\times S^2 \times S^3 \times C^3$, where $C^n$ denotes $n$ categorical covariates. The model is defined in the Supplementary Material, and the output \code{data.frame} is henceforth referred to as \code{toy_df}.
\begin{CodeChunk}
\begin{CodeInput}
R> X_toy <- as.matrix(toy_df[,-13])
R> Y_toy <- as.numeric(toy_df[,13])
R> n_toy <- length(Y_toy)
R> ## As in the Boston case: subset into training and hold-out
R> sample_toy <- sort(sample.int(n_toy, n_toy*5/6))
R> <...equivalent definitions omitted...>
R> fit_toy <- AddiVortes(
    x = X_train_T,
    y = Y_train_T,
    metric = rep(c("E", "S", "C"), times = c(4, 5, 3)),
    members = rep(1:4, times = c(4, 2, 3, 3))
  )
\end{CodeInput}
\begin{CodeOutput}
Fitting AddiVortes model to input data...
Covariate summary: 4 continuous, 5 spherical, 3 categorical.
Categorical covariates are expanded to 6 one-hot encoded binary columns, 
with the first level of each categorical variable used as the reference category.

Input dimensions: 500 observations, 15 covariates
Model configuration: 200 tessellations, 12000 total iterations (500 burn-in)
<...>
\end{CodeOutput}
\end{CodeChunk}

The default behaviour of \code{AddiVortes} is to one-hot encode the categorical covariates, in accordance with \pkg{BART} and is mentioned in the fit summary. We also see that the summary of the covariate space describes the structure of the space, identifying the four Euclidean, five spherical, and three categorical covariates.

We may compare this to when no geometric structure is imposed on the space, so that all continuous covariates are treated as Euclidean:
\begin{CodeChunk}
\begin{CodeInput}
R> fit_toy_flat <- AddiVortes(
    x = X_train_T,
    y = Y_train_T
   )
R> fit_toy$inSampleRmse
R> fit_toy_flat$inSampleRmse
\end{CodeInput}
\begin{CodeOutput}
[1] 1.812158
[1] 2.192436
\end{CodeOutput}
\end{CodeChunk}

If instead we wish to treat the categorical covariates without recourse to one-hot encoding, we set \code{catOnehot = FALSE}.
\begin{CodeInput}
R> fit_toy_no_onehot <- AddiVortes(
    x = X_train_T,
    y = Y_train_T,
    metric = rep(c("E", "S", "C"), times = c(4, 5, 3)),
    members = rep(1:4, times = c(4, 2, 3, 3)),
    catOnehot = FALSE
  )
\end{CodeInput}
Note that, if membership of covariates is unambiguous, then the \code{members} argument is not required. For instance, if we instead fit to the covariate set without including the $S^2$ subspace, the member argument is optional.
\begin{CodeInput}
R> fit_toy_reduced <- AddiVortes(
     x = X_train_T[,c(1:4, 7:12)],
     y = Y_train_T,
     metric = rep(c("E", "S", "C"), times = c(4, 3, 3))
   )
\end{CodeInput}

We also note that, for metric spaces that contain subspaces of different covariate type, we may wish to change the relative contribution of each subspace to the overall metric distance. With the default one-hot encoding, \code{catScaling} sets the numeric level of each binary indicator. With \code{catOnehot = FALSE}, a mismatch on categorical column \(k\) contributes \(w_k\times 2/d_k^2\), where \(d_k\) is the largest integer code of that column in the training data and \(w_k\) is the corresponding entry of \code{eskinWeight}. The default \(w_k=1\) therefore gives a smaller cost as the number of levels grows, and \(w_k=d_k^2/2\) makes every mismatch contribute 1. Further choices of metric are discussed in \cite{gosling2026distance}.

There are multiple other variants possible within the AddiVortes framework, either as direct extensions of the two presented here or more general changes to the prior specification or likelihood calculation (for example, an AddiVortes analogue to softBART). We do not detail these here, save only to note that many of these variants and extensions are mutually compatible. For instance, one may consider a classification problem where covariates themselves are non-continuous (and even generally non-Euclidean).

\section{Conclusion and Discussion}\label{sec:conclude}

The AddiVortes framework, in common with many other ensemble models, allows for fast and flexible fitting of multiple weak, interpretable, models to produce a combined model with high predictive power. The use of Voronoi tessellations as the measure by which covariate combinations are separated naturally incorporates non-axis-aligned covariate splits, allows a per-tessellation control on complexity via covariate subset choice and number of Voronoi cells, and is readily extensible to exotic covariate spaces such as non-Euclidean or categorical covariates, or a combination of different covariate types. Benchmarking against contemporary alternative aggregate modelling methods shows favourable performance, both in terms of predictive accuracy and computational cost, and the \pkg{AddiVortes} package structure allows for user-friendly specification and investigation within \proglang{R} while leveraging computational efficiencies accessed via \proglang{C++} implementation.

The flexibility of the mathematical framework underpinning the process induces a number of possible extensions to the package itself. While we have detailed the incorporation of mixed covariate spaces, where the component dimensions can be a combination of Euclidean, spherical, and categorical, this is not an exhaustive list. Covariate sets embedded in any valid metric space may be considered, with only a change to the calculation of cell membership: for instance, incorporating Hellinger distance \citep{hellinger1909neue} for distributional covariates or Graph Edit Distance \citep{sanfeliu1983distance} where covariates are themselves a graph are both straightforward in a way not necessarily true of other methods. While the implementation of such distance measures cannot (easily) be achieved by an end-user of \pkg{AddiVortes} at present, we anticipate that future versions of the package will include such measures natively.

Four further extensions use the same backfitting scheme and are not part of the package described here. A heteroscedastic model \citep{stone2025h} would place a second tessellation ensemble on the log residual variance, so that $\sigma^2$ can depend on $\vect{x}$. A non-Gaussian sampling model, such as a $t$ likelihood or a count likelihood, would leave the tessellation geometry unchanged and would alter the partial residuals passed to each update. The covariate-inclusion prior can be replaced by a Dirichlet prior on the splitting proportions, as in \citet{linero2018bayesian}, when a different pattern of sparsity is required. Hard cell membership can likewise be relaxed, in the same spirit as softBART, so that a point draws a weighted contribution from more than one cell in a tessellation. These changes are compatible with the classification model and with the non-Euclidean metrics above. We have not implemented them in the present version of \pkg{AddiVortes} so as not to overload the package and functions.

\bibliography{references}

\appendix
\section{Datasets for Comparison}\label{app:data}

In Section~\ref{subsec:compare}, we compare the performance of \pkg{AddiVortes} against BART and random forests, both in terms of predictive performance and speed. The datasets, and the packages they have been loaded from for this comparison, are summarised in Table~\ref{tab:data}.

\begin{table}
\centering
\begin{tabular}{r|p{10em}|c|c|c|c}
    \textbf{Dataset} & \textbf{Description} & \textbf{Package} & \textbf{n} & \textbf{p} & \textbf{y} \\
    \hline
    mcycle & Simulated motorcycle accident data & \pkg{MASS} & 133 & 1 & \texttt{accel} \\
    Hitters & Baseball fielding data & \pkg{ISLR} & 322 & 16 & \texttt{Salary} \\
    midwest & Demographics from 2000 US census & \pkg{ggplot2} & 437 & 23 & \texttt{percbelowpoverty} \\
    Boston & Boston housing data & \pkg{AddiVortes} & 506 & 11 & \texttt{y} \\
    Crime & Violent crime statistics & \pkg{plm} & 630 & 8 & \texttt{crmrte} \\
    quakes & Earthquake data from Fiji & \pkg{datasets} & 1000 & 4 & \texttt{stations} \\
    Weekly & Weekly percentage returns from S\&P 500 & \pkg{ISLR} & 1089 & 6 & \texttt{Today} \\
    EuStockMarkets & Daily closing price of European stock indices & \pkg{datasets} & 1860 & 3 & \texttt{FTSE} \\
    Ames & Iowa housing data & \pkg{AmesHousing} & 2930 & 34 & \texttt{Sale\_Price} \\
    abalone & Abalone data & \pkg{less} & 4177 & 7 & \texttt{V8} \\
    txhousing & Texan housing data & \pkg{ggplot2} & 8602 & 5 & \texttt{inventory}
\end{tabular}
\caption{Datasets used for the predictive accuracy and timing benchmarking in Section~\ref{subsec:compare}. The specific package used to load the datasets is included, as well as the number of observations $n$ and number of covariates $p$; the name of the response variable in the dataset is indicated in $y$.}
\label{tab:data}
\end{table}

\section{Non-Euclidean Toy Model}\label{app:toymod}
The toy model used in \ref{subsec:noneuc} has covariates $\vect{x}=(x_1, \dots, x_{12})$ embedded in $\mathbb{R}^4\times S^2 \times S^3 \times C^3$, where the Euclidean covariates have domain
$$[-10, 10]\times[0, 5]\times[1, 2]\times[-3, 3],$$
and the categorical covariates $(x_{10}, x_{11}, x_{12})$ have $3$, $2$, and $4$ levels respectively, denoted A, B, C, D. The toy model response arises from the following functional definitions:
$$
a(x) = \begin{cases} 0.5 & x = \text{A} \\ 2 & x = \text{B} \\ 1 & x = \text{C} \end{cases},
\hspace{5mm}
b(x) = \begin{cases} 10 & x = \text{A} \\ -10 & x = \text{B} \end{cases},
\hspace{5mm}
c(x) = \begin{cases} 0 & x = \text{A} \\ 2 & x = \text{B} \\ -1 & x = \text{C} \\ 1 & x = \text{D} \end{cases}
$$
\begin{align*}
f(x) =& a(x_{10})\left(x_1^2+\frac{1}{2}x_1 x_2+\frac{1}{5}x_4^3-\frac{1}{3}x_1 x_2 x_3+\frac{1}{10}x_3^2x_4\right) \\
&+\sin(4x_5)\cos(x_6)-\cos^2\left(\frac{1}{2}x_6\right) + b(x_{11}) \\
&+\left(\cos(x_7) + \sin(x_8) - \cos(x_8)\sin(x_9)\right)^{c(x_{12})}.
\end{align*}

The data used to fit the various methods to is generated from this function, along with additional zero-mean noise $\epsilon\sim\mathcal{N}(0, 16)$. The corresponding \proglang{R} function that generates the training and test data, included in the Supplementary Code, is reproduced here for completeness.
\begin{CodeInput}
R> toy_model <- function(pt) {
R>    x <- as.numeric(pt[1:9])
R>    r_res <- x[1]^2 + 0.5 * x[1] * x[2] + 0.2 * x[4]^3 - 
        x[3] * x[2] * x[1] / 3 + x[3]^2 * x[4] / 10
R>    s1_res <- sin(4 * x[5]) * cos(x[6])-cos(x[6] / 2)^2
R>    s2_res <- cos(x[7]) + sin(x[8]) - cos(x[8]) * sin(x[9])
R>    cat1_res <- switch(
        pt[10],
        A = 0.5,
        B = 2,
        C = 1
      )
R>    cat2_res <- switch(
        pt[11],
        A = 10,
        B = -10
      )
R>    cat3_res <- switch(
        pt[12],
        A = 0,
        B = 2,
        C = -1,
        D = 1
      )
R>    oval <- r_res * cat1_res + s1_res + cat2_res + s2_res^cat3_res
R>    return(oval + rnorm(1, 0, 4))
R> }
\end{CodeInput}

\end{document}